\documentclass[a4paper,11pt]{article}
\usepackage{pos}
\manuallySeparateAuthors

\title{Highlights from the Pierre Auger Observatory}
\author*[a]{A. D. Supanitsky}
\author[b]{ for the Pierre Auger Collaboration}

\affiliation[a]{Instituto de Tecnologías en Detección y Astropartículas (ITeDA, CNEA-CONICET-UNSAM),\\
Av. Gral Paz 1499, Buenos Aires, Argentina}

\affiliation[b]{Observatorio Pierre Auger, Av. San Martín Norte 304, 5613 Malargüe, Argentina\\
Full author list: \url{https://www.auger.org/archive/authors_2026_08.html}}

\emailAdd{spokespersons@auger.org}
\abstract{The Pierre Auger Observatory, located in the Province of Mendoza, Argentina, is the largest cosmic-ray 
observatory in the world, covering an area of about 3000~km$^2$. Its hybrid design combines a surface array of more 
than 1600 water-Cherenkov detectors with 27 fluorescence telescopes that overlook the atmosphere above it. The 
Phase-I dataset, collected between 2004 and 2022, has revealed several key properties of ultra-high-energy cosmic 
rays: a large-scale anisotropy in their arrival directions, and distinct features in the energy spectrum, such as 
the instep and the suppression at the highest energies. These data also provide evidence that intermediate-mass 
nuclei contribute significantly to the flux at the highest energies. In this contribution, we summarize the 
main results obtained with the Phase-I data and discuss their astrophysical implications.}

\FullConference{43rd International Conference on High Energy Physics (ICHEP 2026)\\
30 July to 5 August, 2026\\
Natal, Brazil\\}

\begin{document}
\maketitle

\section{Introduction}

Ultra-high-energy cosmic rays (UHECRs) are the most energetic particles observed in nature, reaching energies 
above $10^{20}$~eV, far beyond those achievable in terrestrial accelerators. Their study addresses several 
fundamental questions in astroparticle physics: the identification of their sources, the mechanisms capable of 
accelerating particles to such energies, and their mass composition. Because of their extremely low flux, UHECRs 
cannot be detected directly with balloon- or satellite-borne instruments and are instead studied through the extensive 
air showers (EAS) they produce in the atmosphere. More than a century after the discovery of cosmic rays, their origin 
at the highest energies remains unknown. Being charged particles, UHECRs are deflected by Galactic and extragalactic 
magnetic fields, so their arrival directions do not point directly back to their sources. Moreover, interactions with 
the cosmic microwave background and other radiation fields limit the distance from which they can reach the 
Earth, implying that only relatively nearby sources contribute at the highest energies.

Much of the recent progress in this field has come from the Pierre Auger Observatory~\cite{Auger:15}, which has collected 
the largest dataset of UHECRs to date~\cite{Roth:ICRC25}. These particles are studied mainly through three observables: 
the energy spectrum, the mass composition, and the distribution of arrival directions. These are not the only ones, however. 
%The detailed properties of EAS, such as their muon content, also give access to hadronic interactions at energies far beyond 
%those reached by human-made accelerators. Searches for ultra-high-energy photons and neutrinos contribute to multimessenger 
%astronomy and allow tests of physics beyond the Standard Model. 
In this contribution, we summarize the main results obtained by the Observatory on the three main observables. The scientific 
program of the Observatory is considerably broader than what is covered here, and a more complete overview of its recent 
results can be found in~\cite{Roth:ICRC25}.

%Much of the recent progress in this field has come from the Pierre Auger Observatory~\cite{Auger:15}, which has collected 
%the largest dataset of UHECRs to date~\cite{Roth:ICRC25}. These particles are studied mainly through three observables: 
%the energy spectrum, the mass composition, and the distribution of arrival directions. In this contribution, we summarize 
%the main results obtained by the Observatory on each of these observables. 

\section{The Pierre Auger Observatory}

\begin{figure}[t]
\centering
\includegraphics[width=9.5cm]{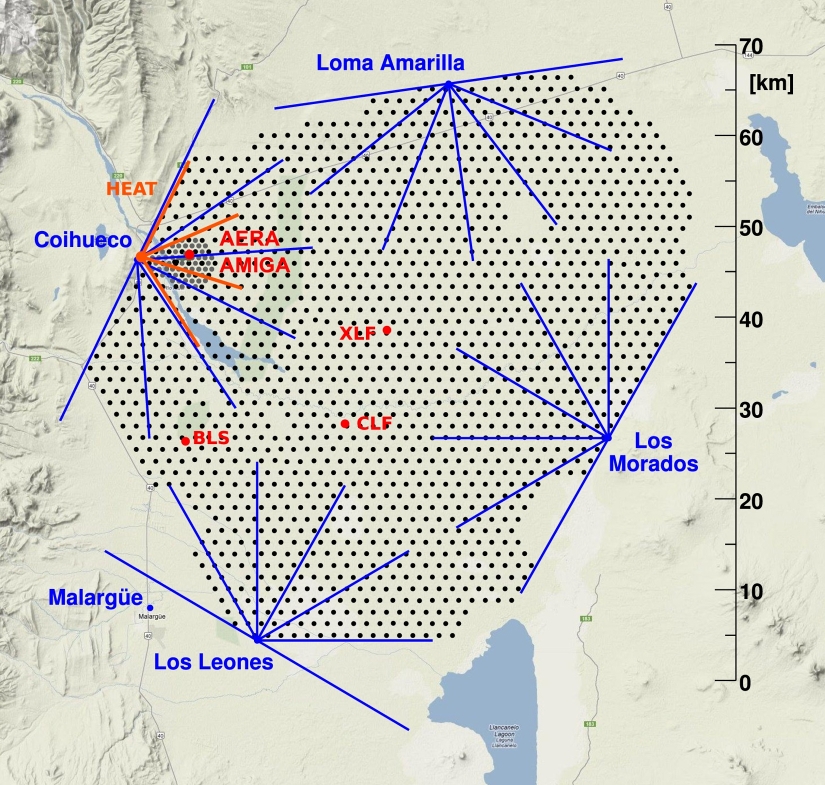}
\includegraphics[width=4.65cm]{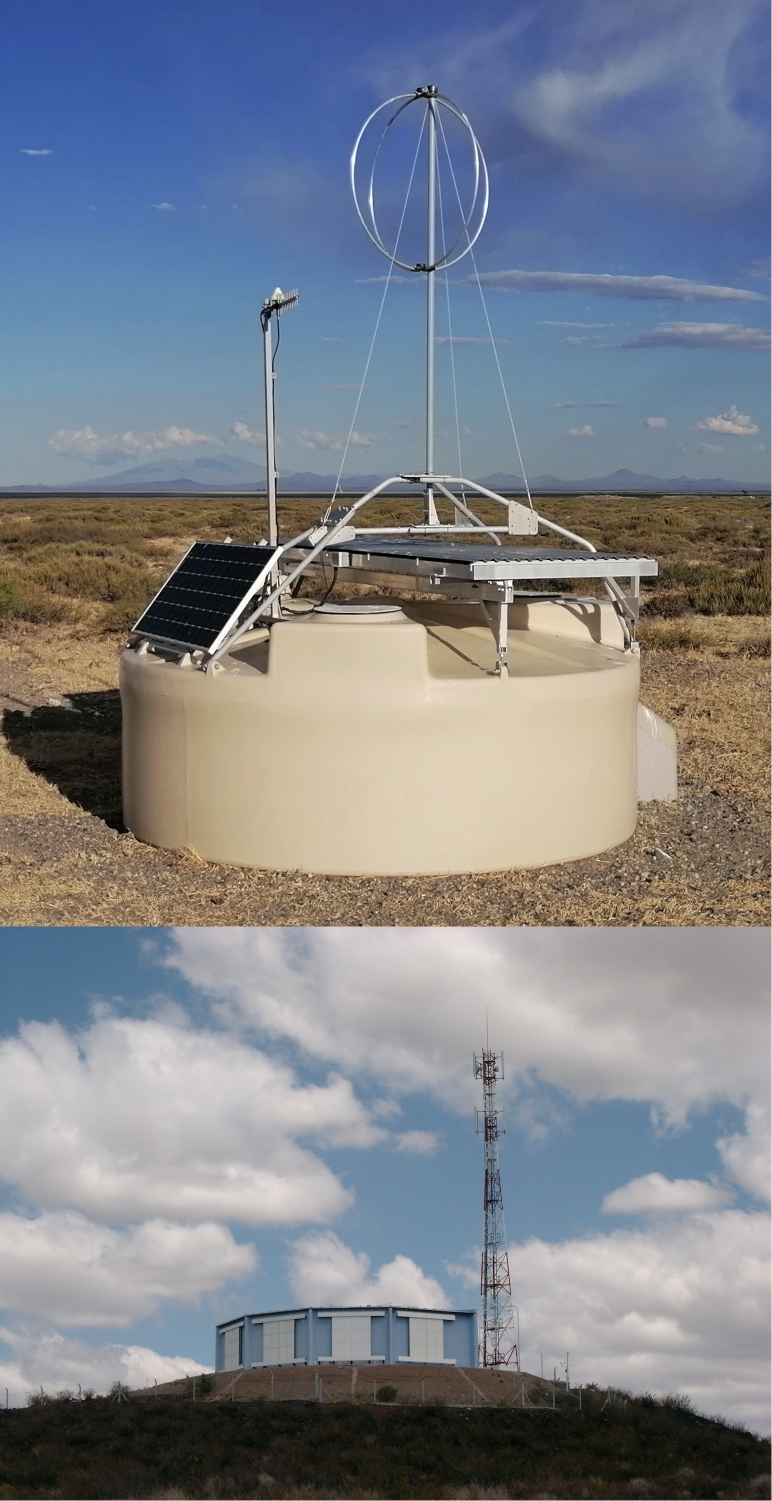}
\caption{Left: layout of the Pierre Auger Observatory. Each dot marks the position of a WCD, and the blue lines 
indicate the azimuthal field of view of the fluorescence telescopes at the four FD sites. The field of view of HEAT 
is shown in orange. Top right: a WCD after the AugerPrime upgrade. Bottom right: one of the FD buildings, each of 
which houses six fluorescence telescopes.
\label{Array}}
\end{figure}

The Pierre Auger Observatory is located near the city of Malargüe, in the south of the Province of Mendoza, 
Argentina. Its surface detector (SD) consists of 1660 water-Cherenkov detectors (WCDs) deployed on a triangular 
grid with a spacing of 1500~m, covering an area of 3000~km$^2$ (left panel of Fig.~\ref{Array}). The WCDs (top 
right panel of Fig.~\ref{Array}) sample at ground level the secondary particles of the extensive air showers produced 
when cosmic rays interact with nuclei in the atmosphere. The fluorescence detector (FD) comprises four buildings 
(bottom right panel of Fig.~\ref{Array}), each housing six telescopes that cover elevations from $3^\circ$ to $30^\circ$. 
These telescopes record the ultraviolet fluorescence light emitted by atmospheric nitrogen molecules excited by the 
charged particles of the shower. Since they can operate only on clear, moonless nights, their duty cycle is about $15\%$.

Near the Coihueco FD site (left panel of Fig.~\ref{Array}), two nested, denser arrays of WCDs with spacings of 750~m 
and 433~m lower the energy threshold of the SD. Three High Elevation Auger Telescopes (HEAT), also located at Coihueco, 
observe fluorescence emission across elevations from $30^\circ$ to $60^\circ$ and thus see the shower maximum of lower-energy, 
shallower-developing showers. Together, the denser arrays and HEAT extend the energy threshold of the Observatory down to 
$\sim 10^{16.8}$~eV and enable detailed composition studies in this energy range. Finally, the Auger Engineering Radio Array 
(AERA), consisting of about 150 radio antennas deployed in the same region, detects showers through their radio emission.

Data taking began in 2004, while the Observatory was still under construction, and the full array was completed in 
2008. A major upgrade of the Observatory, AugerPrime~\cite{AugerPrime}, began in 2021 and was largely completed by 
the end of 2024. Accordingly, the dataset is divided into two periods. Phase~I covers the data taken between 2004 
and 2022 with the detectors of the original design. Phase~II began in 2023 and is planned to continue until at least 
2035; it uses the upgraded detectors together with the newly added detection systems.

The main goal of AugerPrime is to improve the sensitivity of the SD to the primary mass~\cite{AugerPrime}. 
To this end, a Scintillator Surface Detector (SSD) has been installed on top of each WCD of the 1500~m array, and a 
radio antenna on top of each SSD, forming the Radio Detector (RD) (top right panel of Fig.~\ref{Array}). The combination 
of SSDs and radio antennas improve mass sensitivity over nearly the whole sky observed by the Observatory. In addition, 
each WCD of the 750~m and 433~m arrays is paired with an underground muon detector of 30~m$^2$ buried at a depth 
of 2.3~m, which provides a direct measurement of the muon content of the showers with zenith angles up to about $60^\circ$, 
from the second knee to the ankle, allowing detailed composition studies in the region where the galactic to extragalactic 
transition is expected. The upgrade also includes new station electronics with faster sampling and higher resolution, and 
a small photomultiplier in each WCD that extends its dynamic range.

\section{Physics results obtained with Phase-I data}

\subsection{The energy spectrum}

\begin{figure}[!ht]
\centering
\includegraphics[width=9.5cm]{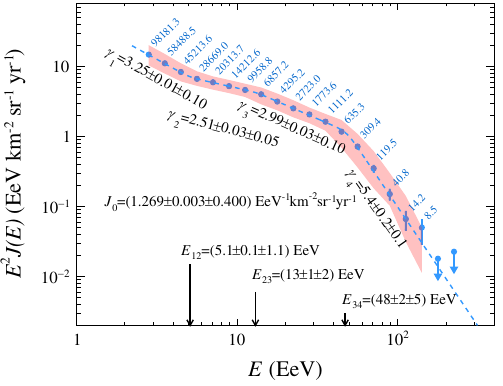}
\caption{Energy spectrum of UHECRs, multiplied by $E^2$, as a function of the primary energy (from 
Ref.~\cite{AugerSpec:25}). The number of events in each energy bin is indicated. The red band shows the systematic 
uncertainties, and the dashed line is the fit to the data with the function described in Ref.~\cite{AugerSpec:25}.
\label{Spec}}
\end{figure}

The Phase-I data is large enough  to allow a very precise measurement of the energy spectrum. Figure~\ref{Spec} 
shows the spectrum above 2.5~EeV  obtained by combining SD measurements of vertical ($\theta \leq 60^\circ$) 
and inclined ($60^\circ < \theta \leq 80^\circ$) showers~\cite{AugerSpec:25}. The two event classes require different 
reconstruction methods (see for instance Ref.~\cite{AugerSpec:25} and references there in). The footprint of a vertical 
shower on the ground is approximately symmetric around the shower axis. In inclined showers, by contrast, most of 
the electromagnetic component (electrons, positrons and photons) is absorbed in the atmosphere, so the signal at 
ground is dominated by muons. These muons are deflected by the geomagnetic field, producing an asymmetric 
footprint that depends on the arrival direction of the shower relative to the local geomagnetic field. In both cases, the 
SD energy estimator is calibrated with hybrid events, detected simultaneously by the SD and the FD. Because the FD 
measures the energy deposited in the atmosphere calorimetrically, the energy scale is nearly independent of air-shower 
simulations, which would otherwise introduce large systematic uncertainties. The systematic uncertainty of the energy 
scale is about $14\%$, and the resulting systematic uncertainty on the flux is shown as the red band in Fig.~\ref{Spec}.

The fit of the spectrum (dashed line in Fig.~\ref{Spec}) reveals three spectral features: the ankle at $E_{12} \simeq 5$~EeV, 
the instep at $E_{23} \simeq 13$~EeV, and the suppression at $E_{34} \simeq 48$~EeV. The instep, a steepening of the 
spectrum discovered by the Pierre Auger Collaboration, is observed with a significance of $5.5\,\sigma$~\cite{AugerSpec:25}.

\subsection{The mass composition}

Because the primary particle is observed only through the air shower it initiates, its mass must be inferred indirectly. 
The two observables most sensitive to the primary mass are the atmospheric depth of the shower maximum, 
$X_\textrm{max}$, which the fluorescence telescopes measure directly, and the muon content of the shower, which is 
measured directly with dedicated muon detectors. At a given energy, heavier primaries develop higher in the 
atmosphere than lighter ones and therefore have, on average, smaller values of $X_\textrm{max}$. Heavier primaries 
also produce showers with a larger muon content.

\begin{figure}[!ht]
\centering
\includegraphics[width=14cm]{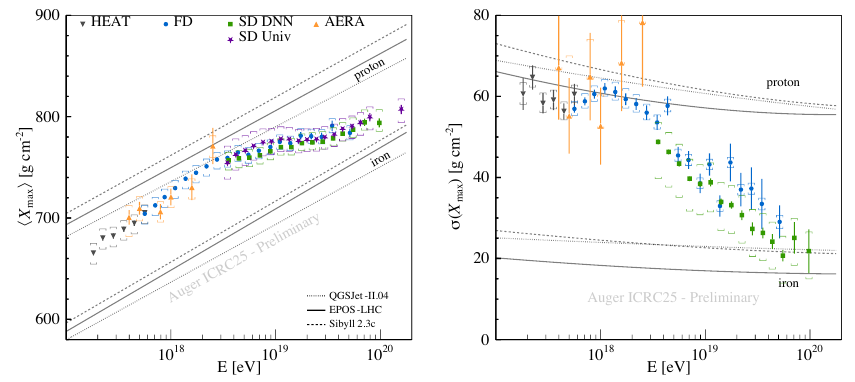}
\caption{Mean (left) and standard deviation (right) of the $X_\textrm{max}$ distribution as a function of the 
primary energy, measured with the FD~\cite{FDXmax}, the SD~\cite{MaxICRC:25,SDXmaxDNN} and AERA~\cite{AERAXmax}. 
Preliminary HEAT measurements~\cite{HEATXmax} are also included. The lines show the predictions for proton and iron 
primaries obtained from air-shower simulations with three high-energy hadronic interaction models.
\label{XmaxM}}
\end{figure}

Figure~\ref{XmaxM} shows the mean and the standard deviation of the $X_\textrm{max}$ distribution measured with 
several techniques~\cite{AugerICRC:25}. Direct measurements of $\langle X_\textrm{max} \rangle$ and 
$\sigma(X_\textrm{max})$ are obtained with HEAT \cite{HEATXmax} at lower energies and with the FD \cite{FDXmax} 
at higher energies. $X_\textrm{max}$ can also be inferred from SD data, for which two indirect methods have been 
developed within the Collaboration: one based on air-shower universality~\cite{MaxICRC:25} and one based on deep 
neural networks (DNNs)~\cite{SDXmaxDNN}. Owing to the $\sim 100\%$ duty cycle of the SD, the number of events 
with an SD-reconstructed $X_\textrm{max}$ is about one order of magnitude larger than for the FD~\cite{SDXmaxDNN}, 
so the SD measurements extend to higher energies. The figure also includes the results obtained with AERA~\cite{AERAXmax}. 
The moments of the $X_\textrm{max}$ distribution obtained with the different techniques are compatible within their total 
uncertainties.

The lines in Fig.~\ref{XmaxM} are the predictions for proton and iron primaries from air-shower simulations. These 
simulations rely on high-energy hadronic interaction models to extrapolate accelerator measurements to cosmic-ray 
energies. The models considered here are EPOS-LHC~\cite{EPOS}, Sibyll~2.3d~\cite{Sibyll} and 
QGSJet-II.04~\cite{QGSJet}. Although their predictions differ, all three models lead to the same qualitative 
picture: the composition becomes progressively lighter from $\sim 0.2$~EeV up to $\sim 3$~EeV, above which the 
trend reverses and the composition becomes increasingly heavier with energy. Hence, at the highest energies the 
flux appears to be dominated by intermediate-mass and heavy nuclei.

\begin{figure}[!ht]
\centering
\includegraphics[width=14cm]{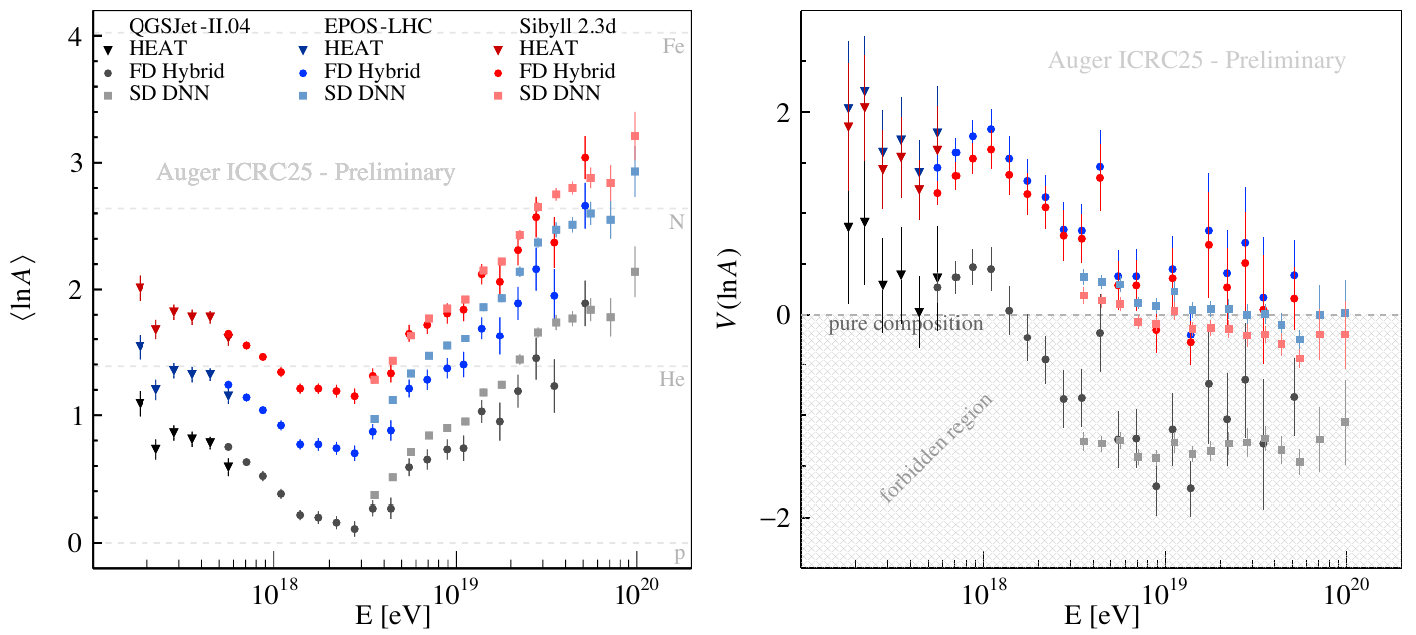}
\caption{Mean (left) and variance (right) of $\ln A$ as a function of the primary energy, derived from the FD, HEAT 
and SD data shown in Fig.~\ref{XmaxM} using the EPOS-LHC, Sibyll~2.3d and QGSJet-II.04 models.
\label{MVlnA}}
\end{figure}

The first two moments of the $\ln A$ distribution, where $A$ is the mass number, can be derived from the measured 
$X_\textrm{max}$ moments using air-shower simulations~\cite{AugerMVlnA}. Figure~\ref{MVlnA} shows the mean 
value of $\ln A$, $\langle \ln A \rangle$, and its variance, $V(\ln A)$, as a function of energy for different datasets 
and the three high-energy hadronic interaction models. The spread between the results obtained from the models 
illustrates the impact of the uncertainties in high-energy hadronic interactions on the interpretation of the data. 
Nevertheless, the change in the trend of the composition at $\sim 3$~EeV is clearly visible for all three models. Above 
$\sim 2$~EeV, the variance obtained with QGSJet-II.04 is negative, i.e.\ it lies in the unphysical region, which indicates 
that this model is incompatible with the data. For the other two models, $V(\ln A)$ is small above $\sim 2$~EeV, showing 
that the primary mass distribution is narrow, that is, the flux contains only a limited mixture of nuclear species at these 
energies.

\subsection{Physical interpretation of the energy spectrum and mass composition data}

\begin{figure}[!ht]
\centering
\includegraphics[width=14cm]{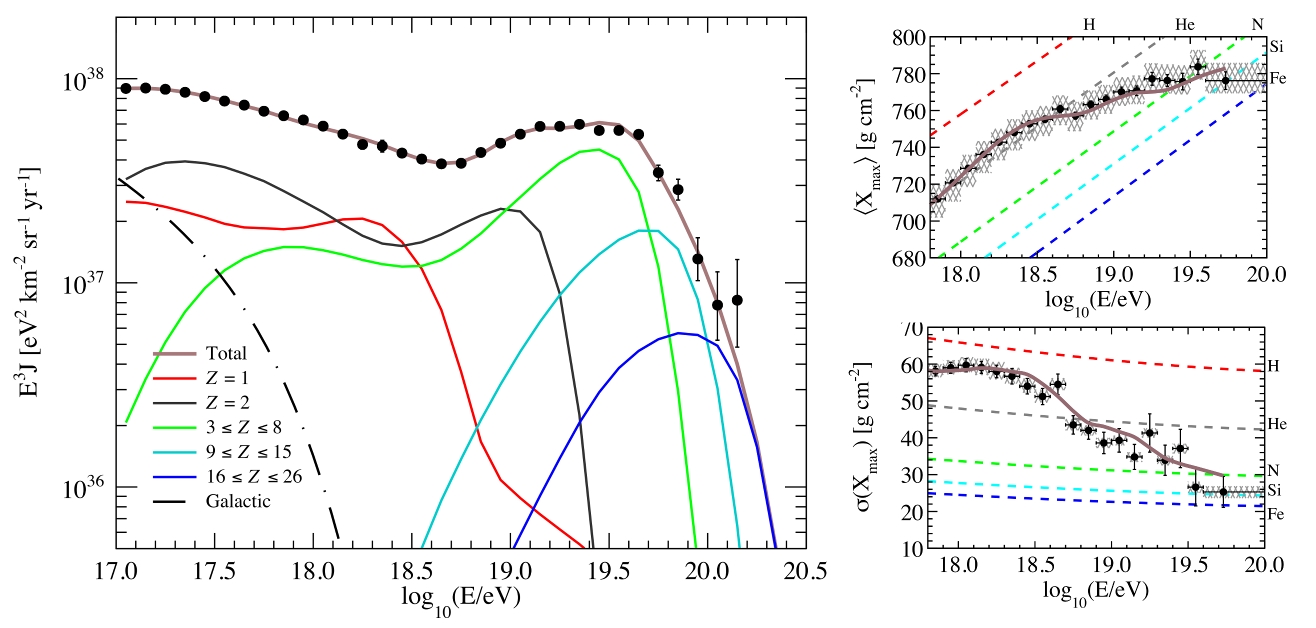}
\caption{Result of the combined fit of the energy spectrum above $10^{17}$~eV (left) and of the first two moments of 
the $X_\textrm{max}$ distribution above $10^{17.8}$~eV (right) for the scenario with two extragalactic populations 
and a Galactic component described in the text (taken from Ref.~\cite{Roulet:ICRC25}), obtained with the Sibyll~2.3d 
model and $\Delta = 2$. 
\label{Fit}}
\end{figure}

The energy spectrum and the $X_\textrm{max}$ distributions can be interpreted jointly within physically motivated 
astrophysical scenarios \cite{AugerFit:24}. In the most recent analysis~\cite{Roulet:ICRC25}, 
the spectrum measured with the SD above $10^{17}$~eV (using the 750~m array below 2.5~EeV and the 1500~m 
array above) and the first two moments of the $X_\textrm{max}$ distributions measured with the FD above 
$10^{17.8}$~eV are fitted simultaneously. The model includes two populations of extragalactic sources, a high-energy 
(HE) one dominating the flux above a few EeV and a low-energy (LE) one dominating at lower energies. Each population 
injects five representative nuclei (H, He, N, Si and Fe) with power-law spectra and rigidity-dependent cutoffs. The model 
also includes a Galactic component, taken from Ref.~\cite{MollerachRoulet:19}, which is still sizable at the lowest 
energies considered. Since the LE population has a steep spectrum, its extrapolation would overshoot the measured flux 
below a few hundred PeV. This is avoided by the magnetic horizon effect: for a finite density of sources embedded in 
turbulent extragalactic magnetic fields, low-rigidity particles from even the closest sources cannot reach the Earth 
within the age of the sources, which suppresses their flux~\cite{GonzalezMollerachRoulet:21}. Figure~\ref{Fit} shows 
the result of the fit obtained with the Sibyll~2.3d model and a cutoff shape $\Delta = 2$ (see Ref.~\cite{Roulet:ICRC25}), 
which gives the best description of the data among the cases considered. The left panel displays the measured spectrum 
together with the total model flux and the contributions at Earth of the Galactic component and of the different 
extragalactic mass groups, while the right panels compare the measured $\langle X_\textrm{max} \rangle$ and 
$\sigma(X_\textrm{max})$ with the model expectations. The HE population requires a very hard injection spectrum 
($\gamma_\textrm{HE} < 0.6$, depending on the hadronic interaction model and on the shape of the cutoff) and a 
low cutoff rigidity of a few EeV. As a consequence, each mass group contributes only in a narrow energy range, which 
naturally reproduces both the increasingly heavy composition above the ankle and the small values of 
$\sigma(X_\textrm{max})$ measured at these energies. The LE population, instead, has a soft spectrum 
($\gamma_\textrm{LE} \simeq 3.4$--3.6) and a lighter composition.

Within this scenario, the spectral features have a natural interpretation in terms of the transitions between 
different mass components. The ankle results from the interplay between the proton component, whose flux decreases 
rapidly above a few EeV, and the helium component of the HE population, which becomes dominant at higher energies. 
Similarly, the instep results from the interplay between the helium component and the CNO group, which takes over at 
energies above $\sim 10$~EeV, while heavier nuclei dominate in the region of the suppression. At the lowest energies, 
the transition from Galactic to extragalactic dominance takes place at about 0.1~EeV, and the fit yields a cutoff 
rigidity for the Galactic component between 15 and 85~PeV, depending on the hadronic interaction model. The flattening 
of the spectrum observed below $\sim 200$~PeV is reproduced by the magnetic-horizon suppression of the light (H and He) 
nuclei of the LE population. Without the magnetic horizon effect, the quality of the fit would worsen considerably 
\cite{Roulet:ICRC25}.

\subsection{Arrival directions}

\begin{figure}[!ht]
\centering
\includegraphics[width=15cm]{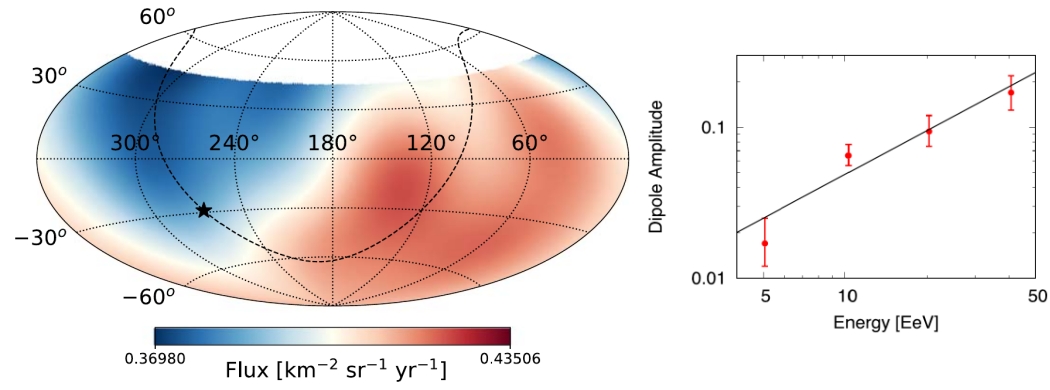}
\caption{Left: flux of cosmic rays with $E \geq 8$~EeV in equatorial coordinates, smoothed with a top-hat window 
of $45^\circ$ radius. The star indicates the Galactic Center and the dashed line the Galactic plane. Right: dipole 
amplitude as a function of energy; the line is a power-law fit to the data points. From Ref.~\cite{AugerAnisoLS:24}.
\label{FSky}}
\end{figure}

The distribution of the arrival directions of UHECRs provides key information about the location of their sources. 
At large angular scales, the full sky coverage of the SD above full efficiency ($E \geq 4$~EeV) allows a 
three-dimensional reconstruction of a dipolar anisotropy \cite{AugerDipole:17}. Using the Phase-I data with an 
exposure of 123{,}000~km$^2$~sr~yr and events with zenith angles up to $80^\circ$, the first-harmonic modulation 
in right ascension for $E \geq 8$~EeV is now detected with a significance of $6.9\,\sigma$~\cite{AugerAnisoLS:24}. 
In the differential energy bin between 8 and 16~EeV alone, the significance reaches $5.7\,\sigma$. The left panel of 
Fig.~\ref{FSky} shows the flux above 8~EeV in equatorial coordinates, where the dipolar pattern is clearly visible. 
For $E \geq 8$~EeV, the total dipole amplitude is $d = 0.073^{+0.010}_{-0.008}$, and it points towards 
$(\alpha_d, \delta_d) = (97^\circ \pm 8^\circ, -38^\circ \pm 9^\circ)$, about $115^\circ$ away from the Galactic 
Center. Even taking into account the deflections that cosmic rays of these energies experience in the Galactic 
magnetic field, such a direction is hard to reconcile with sources distributed in the Galactic disk, so this result 
provides strong evidence that cosmic rays above 8~EeV are of extragalactic origin. Adding a quadrupolar 
component to the analysis does not change this picture, since the quadrupolar moments are found to be 
compatible with zero.

As shown in the right panel of Fig.~\ref{FSky}, the dipole amplitude increases with energy. A fit with 
$d(E) = d_{10}\,(E/10~\textrm{EeV})^\beta$ gives $d_{10} = 0.049 \pm 0.009$ and 
$\beta = 0.97 \pm 0.21$~\cite{AugerAnisoLS:24}. This growth can be explained by the smaller magnetic deflections 
of particles with higher rigidity and by the larger relative contribution of nearby, non-homogeneously distributed 
sources at the highest energies, owing to the reduced horizon caused by interactions with the radiation backgrounds. 

\begin{figure}[!ht]
\centering
\includegraphics[width=15cm]{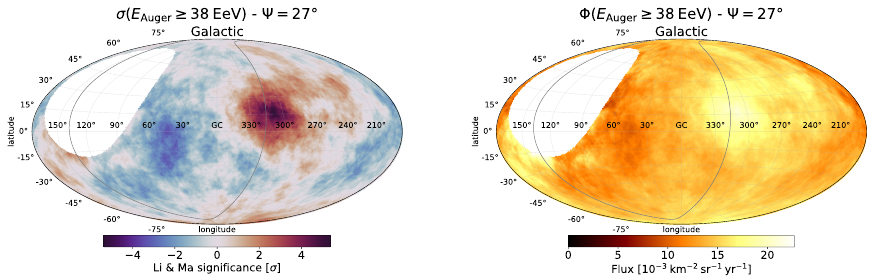}
\caption{Local Li--Ma significance map (left) and flux map (right) for events with $E \geq 38$~EeV, obtained with a 
top-hat window of $27^\circ$ radius, in Galactic coordinates. The gray line indicates the supergalactic plane, and 
the white area is the region of the sky outside the field of view of the Observatory. From Ref.~\cite{Golup:ICRC23}.
\label{AnisoS}}
\end{figure}

At the highest energies, magnetic deflections, which scale as $Z/E$, are smaller and the horizon from which cosmic 
rays can arrive is reduced to a few tens of Mpc. Anisotropies at small and intermediate angular scales could 
therefore point more directly to the sources. Searches for localized excesses have been performed using events 
with $E \geq 32$~EeV and zenith angles up to $80^\circ$, which together give access to about 85\% of the 
sky~\cite{Golup:ICRC23,AugerAniso:22}. In a blind search for overdensities, the number of events observed inside 
circular top-hat windows centered at each direction of the exposed sky is compared with the number expected from 
an isotropic distribution, scanning the energy threshold from 32 to 80~EeV in steps of 1~EeV and the window radius 
from $1^\circ$ to $30^\circ$ in steps of $1^\circ$. The most significant excess is found for $E \geq 38$~EeV within a 
radius of $27^\circ$, in a region centered $2^\circ$ away from the radio galaxy Centaurus~A. The post-trial 
significance of this excess is smaller than the $5 \, \sigma$ discovery threshold. This excess is clearly visible in 
Fig.~\ref{AnisoS}, which shows the local Li--Ma significance map (left) and the flux map (right) for $E \geq 38$~EeV 
and a top-hat window of $27^\circ$, in Galactic coordinates. The hottest region of the sky lies in the Centaurus region, 
close to the supergalactic plane, while a milder excess can be seen near the Galactic South Pole.

A targeted search centered at the position of Centaurus~A, with the same energy and angular scans, finds the smallest 
$p$-value for the same energy threshold and window radius. In this case the post-trial $p$-value is $3.0 \times 10^{-5}$, 
corresponding to $4\,\sigma$ (one-sided)~\cite{Golup:ICRC23}. The arrival directions have also been compared with 
the sky distribution of candidate sources from four astrophysical catalogs (all galaxies, starburst galaxies, all 
AGNs and jetted AGNs), using an unbinned likelihood analysis in which each source is weighted by its electromagnetic 
flux and by the attenuation expected from its distance. The free parameters are the angular spread of the signal 
around the sources and the signal fraction. All catalogs yield their most significant result for $E \geq 38$~EeV and 
similar angular scales, since all of them capture the excess in the Centaurus region. The strongest indication of 
anisotropy is obtained with the starburst-galaxy catalog, which includes NGC~4945 and M83 in the Centaurus region and 
NGC~253 near the Galactic South Pole. It gives a signal fraction of $9^{+7}_{-4}\%$, an equivalent top-hat radius 
of $25^{+13}_{-7}$ degrees and a post-trial significance of $3.8\,\sigma$ \cite{Golup:ICRC23}.

\section{Conclusions}

Phase I data of the Pierre Auger Observatory have greatly advanced our understanding of UHECRs. 
The combined energy spectrum shows the ankle at about 5 EeV, a new steepening (the ``instep'') at about 13 EeV, and a 
strong flux suppression above about 48 EeV. Measurements of the depth of shower maximum show that the composition 
becomes lighter up to about 3 EeV and then progressively heavier, with limited mixing of nuclear species. Above 8 EeV, 
a large-scale dipolar anisotropy with a significance above $6.9\, \sigma$ provides strong evidence for an extragalactic 
origin. At higher energies, intermediate-scale excesses around Centaurus A and correlations with starburst galaxies are 
growing in significance but still below the discovery threshold.

To further investigating the origin of UHECRs, the Observatory has been upgraded in a project called AugerPrime. Each 
surface detector station has been equipped with a scintillator, a radio antenna, and upgraded electronics, and underground 
muon detectors have been deployed in part of the array. These upgrades will improve event-by-event mass estimation and 
enable composition-enhanced anisotropy studies during Phase II, which is planned to continue until at least 2035.

\acknowledgments    

We are very grateful to all agencies and organizations that support the Pierre Auger Observatory 
(\url{https://www.auger.org/collaboration/funding-agencies}).

\end{document}